\documentclass[ 
superscriptaddress,
reprint,
amsmath,
amssymb,
aps,
prb,
]{revtex4-2}
\usepackage{graphicx}
\usepackage{dcolumn}
\usepackage{bm}
\usepackage[hidelinks]{hyperref}
\usepackage{xcolor}

\newcommand{\invcm}{\ensuremath{\mathrm{cm}^{-1}}}

\newcommand{\fig}[1]{{Fig.~{\ref{#1}}}}

\usepackage{mathtools}
\DeclarePairedDelimiter\bra{\langle}{\rvert}
\DeclarePairedDelimiter\ket{\lvert}{\rangle}
\DeclarePairedDelimiterX\braket[2]{\langle}{\rangle}{#1\,\delimsize\vert\,\mathopen{}#2}

\newcommand{\abs}[1]{\left\lvert {#1} \right\rvert}

\newcommand{\be}{\begin{equation}}
\newcommand{\ee}{\end{equation}}

\newcommand{\Fig}[1]{Figure~\ref{#1}}

\newcommand{\eq}[1]{Eq.~\eqref{#1}}

\newcommand{\bea}{\begin{eqnarray}}
\newcommand{\eea}{\end{eqnarray}}
 
\newcommand{\ba}{\begin{array}}
\newcommand{\ea}{\end{array}}

\newcommand{\bl}{\begin{flalign}}
\newcommand{\enl}{\end{flalign}}

\begin{document}
\begin{abstract} 
Hybridizing light and matter has emerged as a powerful route to create light-dressed molecules and materials whose effective properties can differ markedly from those of pristine matter. Here, we investigate the effective quantum coherence properties of molecules that are dressed by quantum light in the context of optical cavities using realistic molecular models and numerically exact methods. 
Specifically, we consider the open quantum dynamics of a molecule where the electronic transition couples to intramolecular vibrations and solvent, and to photons confined by an optical cavity. These simulations are now finally possible by the recent development of a tensor-network decomposition of the Hierarchical Equations of Motion method, as implemented in \texttt{TENSO}. 
The simulations show that  cavity-induced polariton formation dramatically suppresses environmentally driven decoherence, extending electronic coherence lifetimes from the intrinsic $\sim 20$ fs of the bare molecule to the picosecond regime--a $2$--$3$ orders of magnitude enhancement--even in solvent and at room temperature, and well beyond estimates previously obtained using simplified models. 
This enhancement is particularly favorable for partially detuned cavities  that support polaritons with strong photonic character, and for high quality cavities where photon losses are suppressed.
We further demonstrate that these long-lived coherences can be created by weak laser-pulses that confine the photoexcitation within the protected subspace, demonstrating optical addressability. 
Overall, these results establish light--matter hybridization as a route to create molecular-based optically addressable quantum subspaces with tunable and enhanced coherence properties, opening a  path toward molecular-based quantum technologies.
\end{abstract}

\title{Decoherence of a molecule in an optical cavity through numerically exact methods}

\author{Ignacio Gustin}
\altaffiliation{These authors contributed equally}
\affiliation{Department of Chemistry, University of Rochester, Rochester, New York 14627, United States}
\affiliation{Department of Chemistry, University of Toronto, Toronto, ON M5S 3H6, Canada}

\author{Xinxian Chen}
\altaffiliation{These authors contributed equally}
\affiliation{Department of Chemistry, University of Rochester, Rochester, New York 14627, United States}

\author{Juan C. Rodriguez-Betancourt}
\altaffiliation{These authors contributed equally}
\affiliation{Department of Chemistry, University of Rochester, Rochester, New York 14627, United States}
\author{Ignacio Franco}
\email{ignacio.franco@rochester.edu}
\affiliation{Department of Chemistry, University of Rochester, Rochester, New York 14627, United States}
\affiliation{Department of Physics and Astronomy, University of Rochester, Rochester, New York 14627, United States}
\affiliation{The Institute of Optics, University of Rochester, Rochester, New York 14627, United States}

\date{\today}
\maketitle

Molecular polaritons arise when molecular excitations strongly interact with confined electromagnetic modes, such that light and matter become entangled and can no longer be treated as independent degrees of freedom.\cite{garcia-vidal_manipulating_2021,ebbesen_hybrid_2016,feist_polaritonic_2018,ribeiro_polariton_2018,perez-sanchez_simulating_2023,flick_atoms_2017,zeb_exact_2018,scholes_polaritons_2020,kowalewski_cavity_2016,engelhardt_unusual_2022} These hybrid states can exhibit emergent properties distinct from those of pristine molecules, opening opportunities to uncover fundamental principles of light–matter interactions and modulate molecular behavior, as demonstrated in spectroscopy,~\cite{gu_cavity_2023,tiwari_robust_2025}
energy transfer,~\cite{sandik_cavity-enhanced_2025}
and chemical reactivity.~\cite{ahn_modification_2023}
An especially intriguing possibility is to exploit cavity coupling to protect molecular quantum coherence, a key resource for quantum control and quantum technologies. 

Molecules are attractive quantum systems because their compactness and chemical tunability provide access to a rich manifold of electronic, vibrational, rotational, and spin degrees of freedom.\cite{wasielewski2020exploiting,mcardle_quantum_2020,acin_quantum_2018,degen_quantum_2017,gustin2025agente,shapiro2012quantum,Cao2020Quantum,bohn_cold_2017,atzori2019second,nitzan2006chemical,scholes_quantum_2025,NASQuantum,lunghi_computational_2022,wang2019turning} 
This potential is already evident in the ultracold regime, where molecules isolated in optical traps or lattices can sustain long-lived rotational and hyperfine coherences and support high-fidelity state preparation, readout, and entangling operations.\cite{bohn_cold_2017,picard_entanglement_2025} In chemically relevant environments, however, the same richness of internal structure also provides numerous channels through which decoherence can occur. For instance, electronic degrees of freedom couple to  quantum and thermal fluctuations of vibrations and solvent\cite{breuer2002theory,schlosshauer2007decoherence,gustin2025dissipation,gustin2026general,joos2013decoherence,gurlek2025small} which leads to ultrafast coherence loss on  $\sim10$s of femtoseconds,\cite{wang2019quantum,hwang2004electronic,gustin_mapping_2023,gustin_decoherence_2025,fleming_chemical_1990,Vanicek2020,viola1999,scheidegger_search_2022} sharply limiting the use of electronic molecular coherence for quantum applications. Extending coherence lifetimes while retaining molecular chemical complexity would open new opportunities to exploit the breadth of chemical space for quantum science and technology.

Recent advances suggest that light–matter hybridization may provide a route to such protection. Optical cavities have been shown to enhance exciton transport coherence lengths\cite{sandik_cavity-enhanced_2025,steger_long-range_2013,xu_ultrafast_2023,balasubrahmaniyam_enhanced_2023,sanvitto_road_2016,ferreira_microscopic_2022,dhamija_mapping_2024} and enable single-photon emission from molecular systems.\cite{wang_turning_2019,toninelli_single_2021,vogl_compact_2019} More directly, Hu et al.\cite{hu2022tuning} demonstrated theoretically that negatively detuned cavities from a given electronic transition in the single-molecule strong-coupling regime can generate polaritonic subspaces with substantially prolonged coherences, as the increased photonic character of the lower polariton reduces its exposure to molecular environmental fluctuations. In the many-molecule limit, collective delocalization provides an additional protection mechanism by suppressing effective electron–phonon coupling, an effect associated with polaron decoupling and related phenomena in molecular aggregates.\cite{cwik_excitonic_2016,herrera_cavity-controlled_2016,wu_when_2016,takahashi_decoupling_2020,scholes_emergence_2021,chng_mechanism_2024,delpo_polariton_2020,scholes_polaritons_2020, Rouse2024Influence, Kinslow2026Limits} These developments suggest that hybridization with confined photons may provide a route to manipulate one of the most fragile quantum properties of molecules: electronic coherence.

Despite these advances, the magnitude and robustness of cavity-induced coherence protection under realistic molecular conditions remain unclear. Molecular electronic states interact simultaneously with structured intramolecular vibrations and solvent fluctuations, while increasing the photonic character of a polariton introduces a competing decoherence channel through cavity photon loss. Whether substantial coherence enhancements survive these combined effects, which cavity parameters maximize their lifetime, and whether the protected states can be selectively accessed through experimentally realistic optical excitation remain open questions.

Addressing these questions requires a quantum-mechanical treatment of coupled electronic, photonic, and nuclear dynamics that captures system–bath interactions beyond perturbative or markovian approximations. This has recently become computationally accessible through a tree tensor network decomposition of the numerically exact hierarchical equations of motion (TTN-HEOM),\cite{chen2025tree} implemented in the open-source software package \texttt{TENSO}.\cite{Tenso2026} By alleviating the memory bottlenecks of conventional HEOM,\cite{Tanimura2020HEOM,Ikeda2020Generalization} this framework enables simulations incorporating quantum electronic and photonic degrees of freedom, structured intramolecular vibrations, finite-temperature solvent fluctuations, and cavity photon loss, while capturing non-Markovian effects and system–bath interactions to all orders.

Here, we capitalize on these advances to demonstrate that cavity-induced polariton formation can suppress molecular electronic decoherence by two to three orders of magnitude, extending coherence lifetimes from approximately 20 fs in the bare molecule to the picosecond regime, even in solution and at room temperature. We identify the competition between protection through photonic hybridization and decoherence through cavity loss as the central design principle governing this enhancement, with particularly favorable behavior in partially detuned, high-quality cavities. Finally, we show that these long-lived coherences can be selectively prepared using weak laser pulses, establishing light–matter hybridization as a route to optically addressable molecular quantum states with tunable and strongly enhanced coherence properties.

\begin{figure}[htb]
    \centering 
    \includegraphics[width=1.0\linewidth]{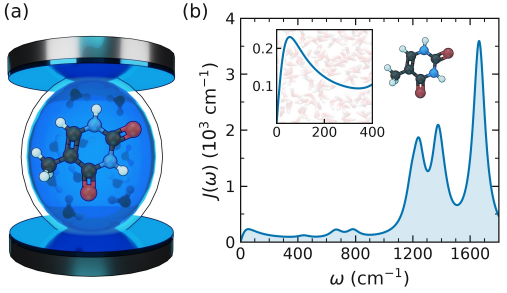}
    \caption{ 
        (a) Schematic illustration of a molecule coupled to a cavity radiation mode, intramolecular vibrations, and solvent. (b) Structured spectral density $J(\omega)$
        detailing the coupling between the electronic molecular transition with intramolecular vibrations and solvent modes (inset) in water at 300 K. Data reconstructed from resonance Raman experiments for thymine,\cite{gustin_mapping_2023} with damping rate of $50$ cm$^{-1}$ for the Brownian oscillators describing the intramolecular vibrations.
    }
    \label{fig:scheme}
\end{figure}

We consider a solvated molecule in a cavity (see \fig{fig:scheme}a) with Hamiltonian
\begin{equation}\label{eq:H-lossless}
H = H_\text{S} +   H_\text{B} + H_\text{SB},
\end{equation}
where
\begin{equation}
H_\text{S} = \omega_0 \ket{e}\bra{e} + \omega_c c^\dagger c + g_{\text{mc}} (\ket{e}\bra{g}c+\ket{g}\bra{e}c^\dagger),
\end{equation}
describes the molecular electronic degrees of freedom, the optical cavity and their coupling {under the rotating wave approximation}. Here, the molecular ground $\ket{g}$ and excited $\ket{e}$ electronic states are separated by an energy $\omega_{0}$. In turn, the cavity is represented by a quantized harmonic oscillator mode with frequency $\omega_c$ with creation/annihilation photonic operators $c^\dagger$/$c$. The electronic transition is coupled to the cavity by $g_{\text{mc}}= \sqrt{\frac{\omega_{c}}{2\epsilon V}}\mu_{eg}$, where $\mu_{eg}$ is the electronic transition dipole along the polarization of light, $V$ the cavity volume, and $\epsilon$ the permittivity inside the cavity. The molecular vibrations and solvent can be appropriately captured through a collection of harmonic oscillators,\cite{feynman_theory_1963,Caldeira1981} with Hamiltonian $H_\text{B} = \sum_k \omega_k a_k^\dagger a_k$, where  $a_k^\dagger$ and $a_k$ are the creation and annihilation operators for the $k$-th bath mode with frequency $\omega_k$. The electron-nuclear interactions 
\begin{align}
H_\text{SB} &= Q_\text{S} \otimes X_\text{B} = Q_\text{S} \otimes \sum_k g_k(a_k^\dagger + a_k) \label{eq:hamiltonian-bath}
\end{align}
introduce electronic relaxation and dephasing into the dynamics.  Here, $Q_\text{S} = \frac{1}{2}(\ket{g}\bra{g} - \ket{e}\bra{e})$ describes the coupling through which quantum and thermal nuclear fluctuations modulate the electronic energy gap,  and $g_k$ the coupling strength to the $k$-th nuclear mode. Throughout this work, we adopt atomic units where $\hbar = 1$.

As a realistic model of a molecule in solution, we choose parameters extracted from resonance Raman experiments for thymine nucleotide  in room temperature water as detailed in Ref.~\onlinecite{gustin_mapping_2023}. In this case, $\omega_0=35,650~\invcm$ (4.42 eV) and the $\{g_k\}$ are defined by the experimentally determined bath spectral density\, $J(\omega)= \sum_k |g_k|^2\delta(\omega -\omega_k)$, which is reproduced in \fig{fig:scheme}b. Specifically, this  highly structured spectral density consists of 8 peaks describing the coupling to intramolecular vibrations and a broad low frequency feature (shown in the inset) describing the influence of solvent.\cite{gustin_mapping_2023}

The hybrid light-matter states or polaritons are eigenstates of $H_\text{S}$.\cite{garcia-vidal_manipulating_2021,feist_polaritonic_2018,kowalewski_cavity_2016} In the single-excitation subspace, spanned by  $\ket{g1}$ (molecule in ground state, one photon in cavity) and $\ket{e0}$ (molecule in excited state, zero photons in cavity), they are given by
\begin{equation} \label{eq:polariton-basis}
    \begin{split}
        \ket{-} &= \cos\theta \ket{g1} + \sin\theta \ket{e0} \\
\ket{+} &= -\sin\theta \ket{g1} + \cos\theta \ket{e0}.
    \end{split}
\end{equation}
Here the lower  $\ket{-}$ and upper $\ket{+}$ polaritons have energies
\begin{equation}
\omega_\pm = \frac{\omega_0 + \omega_c}{2} \pm \sqrt{g_{\text{mc}}^2 + \delta_c^2/4},
\end{equation}
where $\delta_c = \omega_c - \omega_0$ is the cavity-molecule detuning and the mixing angle $\theta \in [0, \pi/2]$, given by $\tan2\theta = -2g_{\text{mc}}/\delta_c$, determines the hybridization between the molecular excitation and the cavity photon. We investigate the coherence properties between these light-dressed states in the presence of a thermal nuclear environment and lossy cavities using the TTN-HEOM~\cite{chen2025tree, Tenso2026}. In our approach, we explicitly propagate the dynamics of the density matrix $\rho(t)$ of electrons and photons in the cavity, while capturing the influence of intramolecular vibrations, solvent and the electromagnetic environment implicitly through the HEOM. See Methods for additional computational details. 

Consider first a lossless cavity where the excitation is restricted to the molecule and the cavity mode, and decoherence of the resulting hybrid light–matter states arises from their interaction with intramolecular vibrations and solvent. For numerical convenience, we primarily consider a coupling strength $g_{\mathrm{mc}} = 806.6$ cm$^{-1}$ (0.1 eV) characteristic of those achievable experimentally with large molecular ensembles interacting with a cavity mode.~\cite{perez-sanchez_simulating_2023} For a single molecule, the coupling is expected to be substantially smaller ($\sim 10^{-5}$ eV~\cite{pscherer_single-molecule_2021}). To investigate how reducing the coupling affects the identified phenomenology, we additionally consider $g_{\mathrm{mc}} = 0.05$ and $0.01$ eV. Throughout, we focus on the dependence on the dimensionless ratio $\delta_{\mathrm{c}}/g_{\mathrm{mc}}$, as this quantity determines the mixing angle $\theta$ of the polaritons in  \eq{eq:polariton-basis}.

\begin{figure*}[htbp]
    \centering  
    \includegraphics[width=1.0\linewidth]{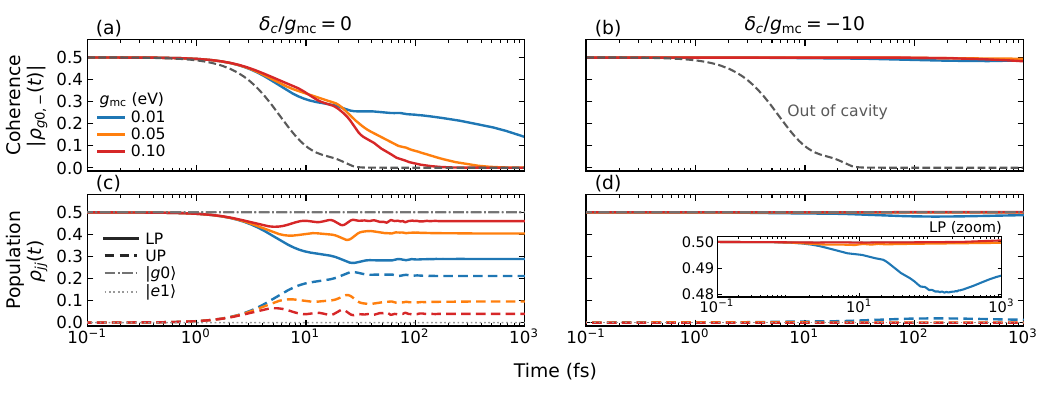} 
    \caption{ (a)-(b) Coherence decay and (c)-(d) population dynamics  for a molecule in a resonant $\delta_c=0$ (left) and negatively detuned  $\delta_c/g_{\text{mc}}=-10$ (right) cavity initially in a superposition 
    $ \ket{\phi_{- g0}} = \frac{1}{\sqrt{2}}\left(\ket{-} + \ket{g0}\right)$. The light-matter coupling strength was chosen to take three values: $g_{\text{mc}}=0.1$, $0.05$ and $0.01$~eV. For comparison, the decoherence dynamics of the bare molecule, initialized in $\ket{\phi_{e g}} = \frac{1}{\sqrt{2}}\left(\ket{e} + \ket{g}\right)$, is shown as a  dashed gray line. Time is on a logarithmic scale.}
    \label{fig:LowerP}
\end{figure*}

\Fig{fig:LowerP} shows the exact decoherence dynamics obtained with \texttt{TENSO} for an initial superposition state between the ground state and the lower polariton $\ket{\phi_{- g0}} = \frac{1}{\sqrt{2}}\left(\ket{-} + \ket{g0}\right)$. Specifically, the plot shows the dynamics of the coherence between the ground states $\ket{g0}$ and the lower polariton $\ket{-}$, $|\rho_{g0,-}(t)|=|\bra{g0}\rho(t)\ket{-}|$ {together with the population dynamics of the energy eigenstates and $\ket{e1}$.}  
We consider two distinct cavity-molecule detunings, on resonance ($\delta_{\text{c}}/g_{\text{mc}}=0$) and large negative detuning ($\delta_{\text{c}}/g_{\text{mc}}=-10$). For reference, the decoherence dynamics of the bare molecule (dashed gray) initialized in $\ket{\phi_{e g}} = \frac{1}{\sqrt{2}}\left(\ket{e} + \ket{g}\right)$ decays in approximately $\sim$20 fs. The simulations reveal that placing the molecule within the optical cavity significantly enhances the coherence lifetime compared to the solvated molecule at room temperature. Specifically,  under on-resonance conditions, there is an improvement of approximately one order of magnitude. By contrast, the coherence lifetime is dramatically extended into the picosecond regime for large negative detuning. This represents a substantial improvement of at least two orders of magnitude.

To assess the sensitivity of these results to the light–matter coupling strength, we repeated the simulations at reduced couplings of $g_{\mathrm{mc}} = 80.6$ cm$^{-1}$ (0.01 eV) and $403.3$ cm$^{-1}$ (0.05 eV). For a resonant cavity, the initial stage of the decoherence is approximately independent of $g_{\mathrm{mc}}$ (\fig{fig:LowerP}a) even when the reduced Rabi splitting  between upper and lower polaritons facilitates vibronically induced transitions between them (\fig{fig:LowerP}c). 
The populations approximately stabilize at $t\sim 20-100$~fs. After this time, the weaker $g_\mathrm{mc}$ ultimately yields slower decoherence between $\ket{g0}$ and $\ket{-}$ as the potential energy surfaces associated with these two states become increasingly parallel in conformational space with reduced molecule-cavity coupling (see Fig. 4 in Ref.~\onlinecite{hu2022tuning}). 
For a negatively detuned cavity,  the larger  energy separation between the polaritons and the reduced mixing between the two polariton branches strongly suppress vibrationally induced population transfer, leaving the lower-polariton population nearly intact. The simulations show that, in this regime, the dramatic coherence enhancements persist even as the molecule-cavity coupling is reduced.

\begin{figure}[htb]
    \centering 
    \includegraphics[width=1.0\linewidth]{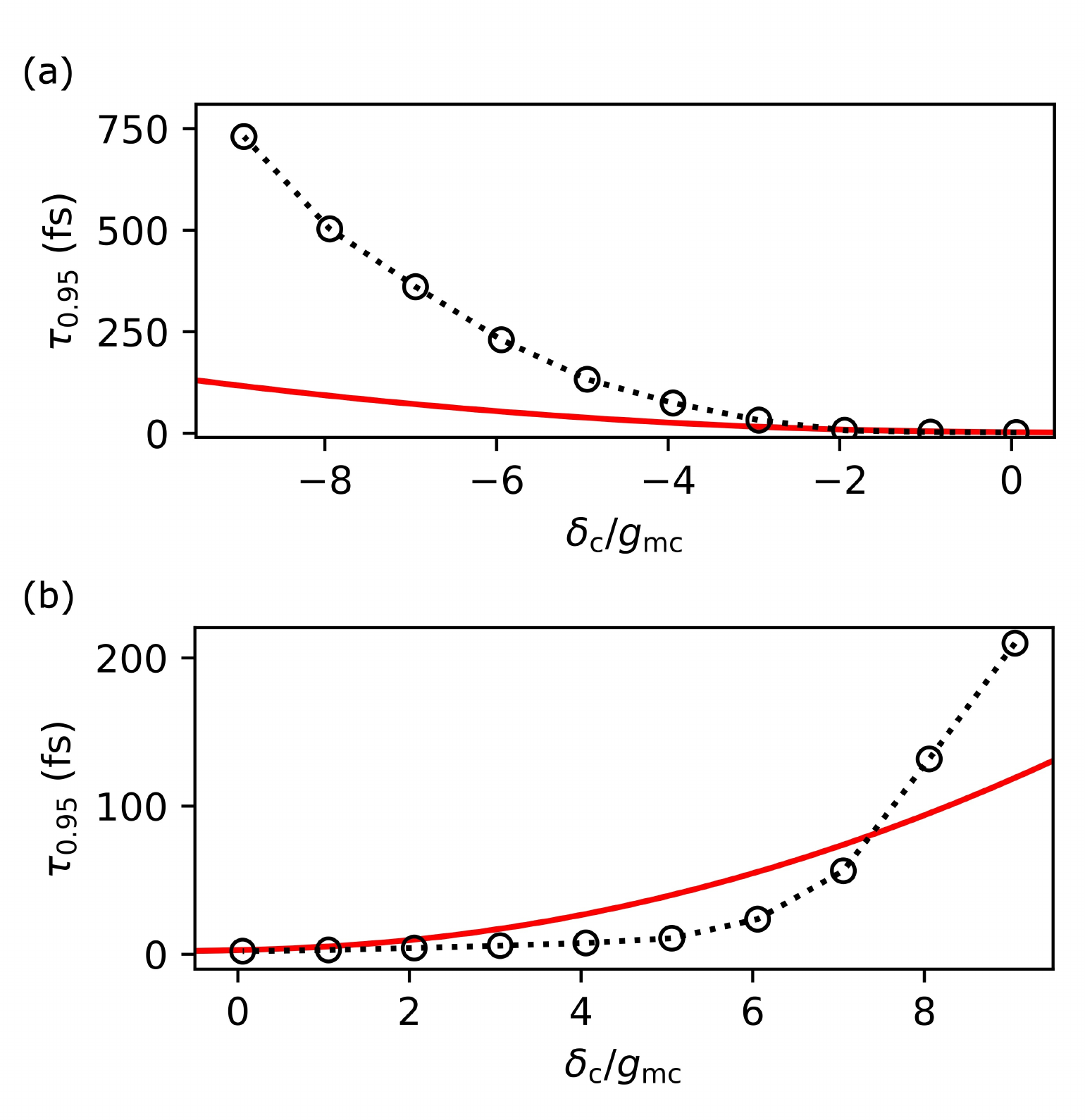}
    \caption{Comparison of coherence lifetimes ($\tau_{0.95}$) obtained from simulations (circles) and the early-time approximation of Hu \emph{et al.}~\cite{hu2022tuning} (solid lines) as a function of normalized detuning ($\delta_{\text{c}}/g_{\text{mc}}$). The lifetime $\tau_{0.95}$ is defined as the time for the initial coherence to decay to 95\% of its starting value. (a) shows results for the system initialized in $ \ket{\phi_{- g0}} = \frac{1}{\sqrt{2}}\left(\ket{-} + \ket{g0}\right)$, while (b) shows results for the initial state $ \ket{\phi_{+ g0}} = \frac{1}{\sqrt{2}}\left(\ket{+} + \ket{g0}\right)$. The light-matter coupling strength is fixed at $g_{\text{mc}} = 0.1$ eV.}
    \label{fig:life}
\end{figure}

To quantify the coherence enhancements due to light-matter hybridization, we computed the time $\tau_{0.95}$ required for coherences to decay to 95\% of their starting value. \Fig{fig:life} shows  $\tau_{0.95}$ for varying detunings with fixed $g_\text{mc}=0.1$ eV.   \Fig{fig:life}a focuses on the coherences between the ground state $\ket{g0}$ and the lower polariton $\ket{-}$. 
In turn, \fig{fig:life}b accounts for coherences between  $\ket{g0}$ and the upper polariton $\ket{+}$.
For small detunings $-3 \lesssim  \delta_\text{c}/g_\text{mc} \lesssim  5$, the intramolecular vibrations in the molecule can resonantly couple the lower and upper polaritons leading to transitions between them. These transitions limit any $\tau_{0.95}$ coherence enhancements by the cavity.

The coherence enhancements become evident once the molecular vibrations cannot induce transitions between polaritonic states, in this case for $\delta_\text{c}/g_\text{mc} \lesssim -3$ for negative detunings and  $\delta_\text{c}/g_\text{mc} \gtrsim 5$. For example, for $\delta_\text{c}/g_\text{mc}=-9$ the $\tau_{0.95}=725$ fs which is $\sim 500$ times slower than the $\tau_{0.95}= 1.5$ fs of the bare molecule. The enhancements for positive detuning, while still considerable, are less than the ones for negative detuning due to the influence of spontaneous emission from the upper to the lower polariton.   Overall, these results shows that inserting molecules in optical cavities can create coherent subspaces with coherence lifetimes that are orders of magnitude longer than the ones  naturally observed.

A qualitative physical picture for these enhanced coherences was advanced by Hu \emph{et al.}\cite{hu2022tuning} Essentially, as the cavity becomes increasingly negatively (or positively) detuned, the lower (or upper) polariton becomes increasingly more photonic in character which leads to a reduction in the effective electron-nuclear interactions. In other words, the potential energy surface of the $\ket{g0}$ state and the lower (or upper) polariton become increasingly parallel in conformational space leading to enhanced coherences. This is because, when the potential energy surfaces are perfectly parallel quantum or thermal fluctuations of the nuclei cannot lead to  fluctuations in the energy gap that introduce dephasing in the dynamics.

Based on a pure-dephasing model, early-time approximation of the dynamics and weak electron-nuclear couplings, Hu \emph{et al.} showed that the decoherence rate inside the cavity is reduced by a simple function of $\delta_\text{c}/g_\text{mc}$,  $\alpha$, with respect to the bare molecular decoherence outside the cavity (Eqs. 9 and 10 in Ref.~\onlinecite{hu2022tuning}). The $\tau_{0.95}$ predictions of this theory are shown by the red lines in \fig{fig:life}.  While the qualitative predictions are correct, there are significant quantitative differences. For positive detunings, the Hu model predicts larger coherence enhancements for $2 \lesssim \delta_\text{c}/g_\text{mc} \lesssim 7$ because it neglects the influence of nuclear-induced transitions between the polaritons.  However, 
overall, the numerically exact calculations show that the actual coherence enhancements are, in fact, much more dramatic than those expected based on Ref. \onlinecite{hu2022tuning}. This is partly because the formulation by Hu invokes a short time approximation of the dynamics where the decoherence decays like a Gaussian, and this model exaggerates the decoherence.\cite{gustin_mapping_2023,gustin_decoherence_2025} 

Naturally,  cavity losses reduce the magnitude of the coherence enhancements. To quantitatively determine the physical limits this imposes,  we introduce a second thermal environment that leads to the spontaneous decay of photons.
The overall Hamiltonian is now given by $H' = H + H_{\text{SB}'}$, with $H$ defined in \eq{eq:H-lossless} and the additional system-bath interaction Hamiltonian
\begin{equation}
    H_{\text{SB}'} =  H_{\text{B}'} + Q'_\text{S}   \otimes X_{\text{B}'},
\end{equation}
where $H_{\text{B}'} = \sum_n \omega_n' b_n^\dagger b_n $, $X_{\text{B}'} =\sum_n g_n' (b_n^\dagger + b_n)$, and $Q'_\text{S} =  c + c^\dagger$ is a photonic operator.
We assume that the external photonic reservoir has a broad, smooth spectral density and couples weakly to the cavity, with a correlation time much shorter than the relevant system timescales. Under these conditions, we can treat cavity losses through a Lindblad master equation~\cite{breuer2002theory, lindblad_generators_1976, lidar2020lecturenotestheoryopen} with Lindblad jump operators $L_1 = c$ and $L_2=c^\dagger$ that introduce additional sources of decoherence. Effectively, $L_2$ does not play an important role as, at room temperature, the absorption of photons at optical frequencies from the free-space electromagnetic field is highly suppressed. The Lindblad equation leads to exponential decay of photons in the cavity at a rate of $\kappa=\omega_c/Q$, where $Q$ is the quality factor. A higher $Q$ factor leads to lower photonic losses.

\begin{figure}[tb]
    \centering  
    \includegraphics[width=1.0\linewidth]{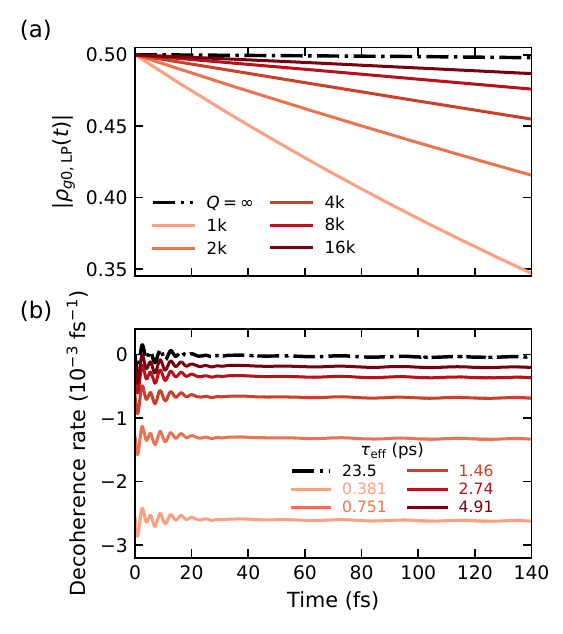} 
    \caption{Early time decoherence and decoherence rate dynamics of a molecule inside a lossy cavity from a superposition of the ground state and lower polariton state $ \ket{\phi_{- g0}} = \frac{1}{\sqrt{2}}\left(\ket{-} + \ket{g0}\right)$ with $\delta_c/g_{\text{mc}} = -10$, and $g_{\text{mc}} = 0.1$ eV. Quality factor $Q$ of the cavity ranges from $1000$ to $16\ 000$. The perfect cavity with $Q = \infty$ is also shown in a dashed-dotted line for comparison.  }
    \label{fig:lossy}
\end{figure}

\Fig{fig:lossy} shows the coherence dynamics and instantaneous decoherence rate between the ground state and the lower polariton in a lossy cavity for $\delta_c/g_{\text{mc}}=-10$ and $g_{\text{mc}}=0.1$ eV. In the absence of cavity losses, coherence remains essentially unchanged over the time window considered (black dashed line), allowing any additional decay to be attributed to photon leakage. The instantaneous decoherence rate initially exhibits transient fluctuations but approaches a nearly constant value after $\sim 40$ fs. As expected, reducing the cavity quality factor $Q$ accelerates decoherence. Realizing the maximum coherence enhancements predicted in the lossless limit therefore requires high-$Q$ cavities with minimal photon leakage, such as high-finesse optical cavities or microresonators, for which quality factors of $Q\sim 10^3$–$10^9$ have been reported.\cite{PRXQuantum.4.030336} Importantly, however, such extreme performance is not necessary to achieve substantial coherence protection. Even a Fabry-Perot cavity with a comparatively modest quality factor of $Q\sim 8000$~\cite{vahala_optical_2003,min_high-q_2009} yields a cavity-induced decoherence rate of only $1/\tau_{\mathrm{c}}\sim 0.36$ ps$^{-1}$, sufficiently small to sustain enhanced molecular coherence on picosecond timescales.

We now demonstrate that these protected coherences can be optically prepared. To this end, we investigate the ability of a pulsed laser resonantly coupled to the $\ket{g0}\to\ket{-}$ transition to create superposition states with long-lived coherence properties. Specifically, we consider photoexcitation with a Gaussian pulse  $E(t) = E_0\,\varepsilon(t)\cos\!\left[\omega_{if}\left(t-t_{0}\right)\right]$ of central frequency $\omega_{if}$, amplitude $E_0$, and envelope
\begin{equation}
\varepsilon(t)=
\begin{cases}
\dfrac{e^{-(t-t_{0})^{2}/2\sigma^{2}}-e^{-t_{0}^{2}/2\sigma^{2}}}
      {1-e^{-t_{0}^{2}/2\sigma^{2}}}, & 0\le t\le 2t_{0},\\[6pt]
0, & \text{otherwise}.
\end{cases}\end{equation}
We use as pulse center $t_0=150~\mathrm{fs}$, and a width $\sigma=50~\mathrm{fs}$ that avoids parasitic excitation. This functional form yields a laser pulse that is only non-zero  in the interval $\left[0, 2t_0=6\sigma \right]$. We choose a Rabi frequency $\mu_{g0-} E_0/\hbar=31~\mathrm{cm}^{-1}$ for the photoexcitation in the $\{|g0\rangle, |-\rangle \}$ manifold and $\mu_{ge} E_0/\hbar=172~\mathrm{cm}^{-1}$ for that in the bare molecule. Here $\mu_{g0-}$  is the transition dipole moment between the lower polariton $\ket{-}$ and the ground state $\ket{g0}$,  and $\mu_{ge} = \langle g|\mu|e\rangle$ that between the molecular electronic states. The central frequency of the pulse is chosen to be at resonance with the relevant transition, i.e. $\ket{g0}\to  \ket{-}$ for the polaritonic case and $\ket{g}\to  \ket{e}$ for the bare molecule.  To capture possible photoexcitation of higher order polaritons, we include in our simulations the second order polaritons $\ket{2-}$ and $\ket{2+}$ associated with two photons in the cavity.

\begin{figure}
    \includegraphics[width=1.0\linewidth]{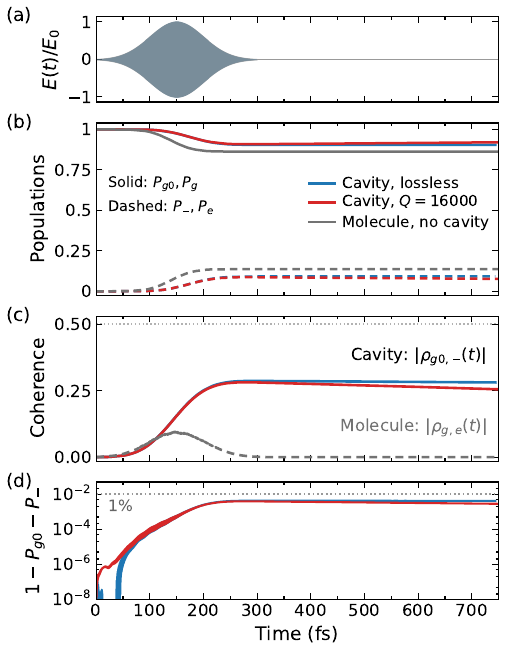}
    \caption{Photoexcitation of the molecule in an optical cavity with a pulsed laser resonantly coupled to the 
    $\ket{g0} \to \ket{-}$ transition. The cavity is chosen to be negatively detuned with {$\delta_\textrm{c}/g_\textrm{mc}=-10$}, which are conditions that support long-lived coherences.
    (a) Driving field; (b) Populations of the ground state $P_{g0}$, lower $P_-$ and upper $\ket{+}$ polariton during and after photoexcitation. (c) Coherences $|\rho_{g0,-}|$ between $\ket{g0}$ and $\ket{-}$. (d) Population leakage out of the subspace spanned by $\ket{g0}$ and $\ket{-}$. The plots shows the dynamics outside the cavity {(gray lines)}, for lossless cavities {(blue lines)}, and for a $Q = 16\,000$ cavity {(red lines)}. Note how the long-lived coherences can be optically created.}
    \label{fig:photo}
\end{figure}

\Fig{fig:photo} shows the photoinduced dynamics. In the absence of the cavity ({gray lines}), the pulse resonantly transfers population from $\ket{g}\to \ket{e}$. However, the ultrafast dephasing due to interaction with the thermal nuclear environment destroys any coherence that is optically generated. A similar effect is seen in resonant cavities (not shown), as the light-matter hybridization does not appreciable mitigate the decoherence due to thermal environment in that case.
By contrast, when the molecule is placed in a negatively detuned cavity with {$\delta_\textrm{c}/g_\textrm{mc}=-10$} ({blue lines}), the pulse is able to create a superposition state between $\ket{g0}$ and $\ket{-}$ with robust coherence properties. In this case, the quantum coherence induced by the laser pulse reaches 0.29 which is $58\%$ of the maximal coherence 1/2. Introducing photon losses by using a cavity with quality factor $Q=16000$ ({red lines})   leaves intact the ability of the laser pulse to create the superposition state and just slightly reduces the lifetime of this superposition on the picosecond of time considered. As shown, the leakages are minimal as $1-P_{g0}-P_{-}\approx 0$ showing the the laser-phototoexcitation can be designed to keep the population in the protected subspace. That is, photoexcitation into higher order polaritons can be suppressed by turning the field slowly and choosing a laser intensity that only generate one-photon processes.

The demonstrated optical addressability of these protected subspaces is highly promising, offering opportunities for coherent control beyond those available with bare molecular electronic transitions. Achieving complete quantum controllability, however, requires overcoming two challenges that become increasingly pronounced as the cavity is negatively detuned to enhance coherence protection.

 First, the transition dipole between the ground state and the lower polariton is given by $\mu_{g0-}= \langle g0|\mu|-\rangle=\mu_{ge}\sin(\theta)$, where
 \begin{equation}
\sin\theta=
\sqrt{\frac{1}{2}\left(1+
\frac{\delta_c}{\sqrt{\delta_c^2+4g_{\mathrm{mc}}^2}}\right)}.
\end{equation}
This transition dipole is maximum at resonance and decreases in magnitude with increasing negative detuning  {($\mu_{g0-}\sim \mu_{ge}g_{\mathrm{mc}}/|\delta_c|$)} as the lower polariton acquires greater photonic character. Consequently, the same conditions that favor longer coherence lifetimes also demand stronger laser fields to prepare quantum superpositions within the protected subspace. Such fields, however, increase the risk of parasitic photoexcitation through unwanted excitation channels.

 Second, implementing Rabi oscillations and quantum gates requires operating beyond linear-response regime, where the driving field can also populate higher order lower (and upper) polaritons. The energy of the $n$th lower polariton $\ket{-n}$ is given by
\begin{equation}
    \omega_{-n}=\left(n-\frac{1}{2}\right)\omega_c + \frac{\omega_0}{2} - \sqrt{\delta_c^2/4 + g_{\mathrm{mc}}^2n},
\end{equation}
with $n=1, 2, \cdots$. The isolated cavity has a harmonic level structure that does not admit a nonlinear response as required for full quantum controllability. The non-linear response required is introduced by the coupling to the molecules which leads to uneven spacing between energy levels or anharmonicities. This anharmonicity is also essential to suppress leakage, as it allows transitions between successive polariton manifolds to be spectrally distinguished.  When the molecule is dispersively coupled to the cavity mode ($\abs{\delta_c}\gg g_\textrm{mc}\sqrt{n}$), the anharmonicity in the Bohr transition frequency between consecutive lower polaritons is $\sim 2g_{\textrm{mc}}^4/\abs{\delta_c}^3$. Suppresing population leakage into higher polariton manifolds therefore requires a driving pulse with sufficiently narrow frequency bandwidth, $\ll 2g_{\mathrm{mc}}^4/|\delta_c|^3$, corresponding to a characteristic turn-on time for the pulse of $\tau \gg |\delta_c|^3/2g_{\mathrm{mc}}^4$.

Thus, increasing the negative detuning to achieve stronger coherence protection simultaneously weakens optical accessibility and imposes progressively longer timescales for spectrally selective control. Although these constraints do not fundamentally preclude coherent quantum operations, longer control pulses place more stringent demands on cavity quality: photon losses must remain sufficiently small for the desired operations to be completed before the protected states decay. Identifying an optimal operating regime therefore requires balancing coherence protection, optical addressability, polariton anharmonicity, and cavity losses.

In conclusion, our numerically exact results --using the recently developed Tensor Network Hierarchical Equation of Motion and \texttt{TENSO}-- establish optical cavities as a powerful  means for the tunable suppression of decoherence in realistic molecular environment, extending coherence lifetimes from tens of femtoseconds for the bare molecule to the picosecond regime and beyond.  Remarkably, this protection persists even for a molecule with intrinsically poor coherence properties, exemplified here by a thymine-like model molecule immersed in room-temperature water, and remains robust across a range of light–matter coupling strengths. By varying the cavity detuning, the degree of light–matter hybridization can be continuously adjusted,  enabling the engineering of protected quantum subspaces with variable rates of decoherence.   We further demonstrate
that these long-lived coherences can be created by weak laser-pulses that confine the photoexcitation
within the protected subspace, demonstrating optical addressability. The phenonomenon is best enacted with present-day  high-quality cavities that  reduce photon losses.
Overall, these results establish light–matter hybridization as a route to create molecular-based optically addressable quantum subspaces with tunable and enhanced coherence properties, opening a path toward molecular-based
quantum technologies.

\setcounter{figure}{0}
\setcounter{equation}{0}
\setcounter{table}{0}
\renewcommand{\theequation}{A.\arabic{equation}}
\renewcommand{\thefigure}{A\arabic{figure}}
\renewcommand{\thetable}{A\arabic{table}}

\section*{Computational Details}

The open quantum dynamics were simulated using the tensor-network Hierarchical Equations of Motion (TTN-HEOM),~\cite{chen2025tree} as implemented in the \texttt{TENSO} software package.~\cite{Tenso2026} These developments build on the bexcitonic generalization of HEOM,~\cite{chen_bexcitonics_2024} which provides a unified framework for different HEOM variants. The HEOM is widely regarded as a gold-standard approach to open quantum dynamics, providing numerically exact results for systems linearly coupled to harmonic environments upon convergence of the hierarchy.~\cite{Tanimura2020HEOM,tanimura_nonperturbative_1990,tanimura_time_1989} The method naturally accommodates time-dependent driving and multiple noncommuting environmental fluctuations without introducing additional physical approximations. Its tensor-network formulation considerably extends its computational reach, enabling simulations of complex, highly structured environments involving numerous components in the spectral density such as those of chemical systems. The equations of motion and implementation details are provided in Refs.~\cite{chen2025tree,Tenso2026}, while the computational parameters employed in the present simulations are specified below.

The experimentally derived spectral density of thymine nucleotide in water is reported in Table S1 of Ref. \onlinecite{gustin_mapping_2023}. It is composed of eight intramolecular vibrational peaks and a broad solvent contribution, yielding 20 features in the decomposition of the bath correlation function into complex exponentials in the HEOM. Finite-temperature effects were incorporated using three Pad\'e\cite{hu2010communication} low-temperature correction terms. The hierarchy was truncated at depth 20 for all simulations, except those with $g_{\mathrm{mc}}=0.05$ and $0.01$ eV and the lossy-cavity simulations of \fig{fig:lossy}, for which the truncation depth was increased to 45. Convergence was verified with respect to hierarchy depth, Pad\'e order, and tensor bond dimensions.

Time propagation was performed using the time-dependent variational principle (TDVP) with an adaptive Dormand--Prince\cite{hairer1993solving} Runge--Kutta integrator of fourth order and a fifth-order error estimator, with absolute and relative tolerances of $10^{-9}$ and $10^{-5}$, respectively. When this integrator exhibited numerical instabilities,  we instead employed the one-site projector-splitting method, retaining the same tolerances for the local integrations.
In the lossy-cavity simulations [\fig{fig:lossy}], photon leakage was incorporated through a Lindblad equation with jump operators $L_1=c$ and $L_2=c^\dagger$.
This allowed the Markovian photonic decay channel to be propagated alongside the molecular HEOM hierarchy.
These simulations employed a maximum tensor bond dimension of 64, and the one-site projector-splitting method with a time step of $0.01$ fs. The instantaneous decoherence rates reported in \fig{fig:lossy}  were obtained directly from numerical differentiation of the propagated coherence, without smoothing. The photoexcitation simulations [Fig.~\ref{fig:photo}] employed the same projector-splitting scheme, maximum bond dimension, and time step, with the hierarchy truncated at depth 20. For these simulations, the cavity Fock space was extended to include up to two photons ($n_{\mathrm{ph}}=0,1,2$), enabling explicit tracking of population leakage from the ${|g0\rangle,|-\rangle}$ qubit subspace into higher polaritonic manifolds.

\begin{acknowledgements}
  This material is based on work supported by the U.S.\ Department of Energy, Office of Science, Office of Basic Energy Sciences, Quantum Information Science Research in Chemical Sciences, Geosciences, and Biosciences Program under Award No.~DE-SC0025334.
\end{acknowledgements}

\bibliography{references}
\end{document}